\documentclass[10pt,conference]{IEEEtran}
\IEEEoverridecommandlockouts

\usepackage{cite}
\usepackage{amsmath,amssymb}
\usepackage{graphicx}
\usepackage{textcomp}
\usepackage{xcolor}
\usepackage{url}

\usepackage{flushend}

\usepackage{mathptmx}            
\usepackage{tikz}
\usetikzlibrary{arrows.meta}

\definecolor{blueF}{HTML}{E3EEF9}   \definecolor{blueB}{HTML}{3B6EA5}
\definecolor{greenF}{HTML}{E6F2E1}  \definecolor{greenB}{HTML}{4E8A3E}
\definecolor{redF}{HTML}{FBE3E3}    \definecolor{redB}{HTML}{B5403C}
\definecolor{fRed}{HTML}{F9DCDC}    \definecolor{fRedB}{HTML}{C76A66}
\definecolor{fYel}{HTML}{FFF3C9}    \definecolor{fYelB}{HTML}{C9A93A}
\definecolor{fOra}{HTML}{FDE6CB}    \definecolor{fOraB}{HTML}{D08A3C}
\definecolor{fGrn}{HTML}{E0F0D9}    \definecolor{fGrnB}{HTML}{6E9E5E}
\definecolor{fPur}{HTML}{E4E1F4}    \definecolor{fPurB}{HTML}{7A70B8}
\definecolor{fPnk}{HTML}{F8DFEC}    \definecolor{fPnkB}{HTML}{C0699A}
\definecolor{fSand}{HTML}{FCEBD3}   \definecolor{fSandB}{HTML}{C08A45}
\definecolor{grey}{HTML}{555555}

\usepackage[acronym,shortcuts,nonumberlist,nopostdot]{glossaries}
\newacronym{llm}{LLM}{Large Language Model}

\begin{document}

\title{Toward Reproducible Prompt Transfer in Collaborative LLM-Assisted Software Engineering}

\author{\IEEEauthorblockN{Andrey Kiselev and Panagiota Chatzipetrou}%
\thanks{A. Kiselev is with the Center for AI, Robotics, and Cybersecurity, \"Orebro University, \"Orebro, Sweden (e-mail: andrey.kiselev@oru.se).}%
\thanks{P. Chatzipetrou is with the School of Business, \"Orebro University, \"Orebro, Sweden (e-mail: panagiota.chatzipetrou@oru.se).}}

\maketitle

\begin{abstract}
Modern software development is being reshaped by LLM-assisted workflows in which developers describe \emph{what} must be done in natural language rather than specifying \emph{how} to do it in code. Yet, the prompt, as the artifact at the center of this workflow, lacks portability, as prompts, even carefully engineered ones, do not reliably reproduce the same output when re-executed by a different developer, at a different time, or against an updated model. We call this the \emph{prompt transferability problem} and argue that it is an under-examined barrier to scaling LLM-assisted development from individual to team practice. This paper names and characterizes the problem, situates it against prior work on AI-assisted coding productivity and LLM non-determinism, and proposes a research agenda to characterize, explain, and mitigate non-transferability in industrial, multi-developer settings.
\end{abstract}


\section{Introduction}
\glspl{llm} have become a popular development tool in software engineering over the past several years. The use of \glspl{llm} involves the use of new development artifacts, such as prompts, instructions, and skills. A critical and under-examined limitation of \gls{llm}-assisted development is the \emph{non-transferability of \gls{llm}-instructions\footnote{In this paper, we use the term \emph{LLM-instructions} to refer to prompts, skills, and other natural language methods of specifying LLM behaviors.}} in the same way as conventional engineering artifacts. In software engineering, source code is close to a deterministic, portable specification: a codebase compiled by different engineers, on different machines, at different times, is expected to yield identical and deterministic results. \gls{llm}-instructions do not share this property. The same prompt, executed twice, can yield code that differs in structure, behavior, and correctness, even under nominally fixed decoding settings~\cite{ouyang2025nondeterminism, klishevich2025determinism}.

This limitation also arises in agentic development. An agentic pipeline is a dynamic execution process in which \glspl{llm} interact with tools, repositories, external information, other agents, and intermediate states. Consequently, an agent, skill, or workflow specification defines a space of possible behaviors rather than a single reproducible execution. Even when the agent instructions, skills, tools, and initial repository state are held constant, different executions may produce different plans, tool calls, intermediate modifications, and ultimately different results. Reproducibility therefore becomes a property not of the agent instructions alone, but of the entire agentic execution environment.
Recent research on agentic software engineering argues that reproducible evaluation of agent pipelines requires logging complete execution traces, reporting environment versions, and evaluating across multiple seeds~\cite{xu2026aiagentsystemsarchitectures}.

These limitations create a multifaceted problem. Firstly, the agentic pipeline utilization becomes limited by the transferability of \glspl{llm} instructions, thus limiting its use to single developers and isolated teams. While significant efforts are invested in creating such development instruments in the right context, these artifacts cannot be reliably transferred between contexts, limiting collaboration and creating knowledge silos. Then, this also creates a specific form of knowledge-transfer problem as expertise invested in prompt engineering and contextualization may not automatically become a portable team artifact: its effectiveness may depend on the execution context in which it was developed. The problem is therefore
that effort of developing \gls{llm}-instructions yields lower organizational value because they are less intrinsically reproducible and transferable than conventional engineering artifacts. Thus the externalization and combination processes of knowledge sharing~\cite{nonaka1994dynamic} within organization becomes disrupted.
In this sense, a key challenge for \gls{llm}-assisted software engineering is to transform tacit, model-dependent prompting knowledge into explicit and verifiable engineering artifacts.

In this paper, we first formalize \gls{llm} instruction transfer as a measurable gap between intra- and inter-actor output divergence, distinguishing it from the technical non-determinism of \glspl{llm}. Second, we report preliminary observations from an exploratory industrial discussion. Third, we review why existing literature on AI-assisted coding productivity and \gls{llm} reproducibility does not yet address transferability as a team-level, organizational property. Fourth, we propose a research agenda
aimed at characterizing, explaining, and ultimately mitigating non-transferability in industrial, multi-developer settings.

\section{The Instruction Transferability Problem}
\label{sec:problem}

Let $P$ denote an LLM instruction (a prompt or a skill) executed under a stated context $C$ to produce an output $O$ (generated code, a patch, or a pull request). Let $\mathrm{eq}(O_i, O_j) \in [0,1]$ denote an equivalence score between two outputs, defined along three dimensions: \emph{semantic equivalence} (do $O_i$ and $O_j$ pass the same acceptance tests?), \emph{structural equivalence} (AST- or diff-level similarity), and \emph{reviewer-judged semantic equivalence} (would a reviewer treat them as the same solution?). A similar model is used by Ouyang et al. to quantify the non-determinism of \gls{llm} code generation~\cite{ouyang2025nondeterminism}, with the exclusion of syntactic similarity, which we do not see as contributing significantly to the actual code equivalence. 

We treat functional equivalence as the primary measure for the studies proposed in Sec.~\ref{sec:agenda}, and the other two as secondary measures. Part of RQ2 is to characterize how often these measures disagree, since such disagreement is itself informative about what ``equivalent'' should mean for LLM-generated code.

For a fixed $(P, C)$, let actors $a, b, \dots$ range over distinct executors.
We define:
\begin{align}
V_{\text{intra}}(P,C) &= 1 - \mathbb{E}_{a}\,\mathbb{E}_{i \neq j}\big[\mathrm{eq}(O_i^{a}, O_j^{a})\big] \\
V_{\text{inter}}(P,C) &= 1 - \mathbb{E}_{a \neq b}\big[\mathrm{eq}(O^{a}, O^{b})\big]
\end{align}
where $V_{\text{intra}}$ is the expected divergence between repeated executions \emph{by the same actor} under fixed configuration -- the non-determinism baseline already characterized at the benchmark level by prior work~\cite{ouyang2025nondeterminism,klishevich2025determinism}. Then, $V_{\text{inter}}$ is the expected divergence between executions \emph{by different actors}. We define the \emph{transferability gap} as
\begin{equation}
\Delta(P,C) = V_{\text{inter}}(P,C) - V_{\text{intra}}(P,C).
\end{equation}
$\Delta \approx 0$ means that inter-actor transfer adds no measurable divergence beyond what repetition alone already produces, and instruction transfer is subsumed by ordinary non-determinism. If $\Delta \gg 0$, changing the actor introduces genuine additional divergence, which is the phenomenon this paper targets and which RQ2 (Sec.~\ref{sec:agenda}) proposes to estimate empirically. 

Therefore, the transferability is a complex problem, arising from a multitude of factors whose contribution can be complex and depend not only on the underlying model, but also the context and environment in which it is being invoked.

\section{Related Work}
\label{sec:related}

There is a number of existing solutions to this problem, often including deployment of local \glspl{llm} and limiting the produced output (e.g. through setting low model temperature and pre-defined seeds).

Research on \gls{llm}-assisted coding has so far concentrated on the \emph{individual} developer's experience and productivity. Vaithilingam et al.\ found that GitHub Copilot did not necessarily reduce task completion time, yet most participants preferred it because it provided a useful starting point~\cite{vaithilingam2022expectation}. Ziegler et al.\ studied how suggestion acceptance rates relate to developers' perceived productivity with Copilot~\cite{ziegler2022productivity}. Both lines of work, along with the broader family of code-generation models they study, trace back to early large-scale code models such as Codex~\cite{chen2021evaluating}. None of this work considers what happens when the prompts and context a developer constructs are exchanged with, or re-executed by, another team member.

A second line of work addresses the non-determinism of \gls{llm} output directly. Ouyang et al.\ conducted a systematic empirical study of ChatGPT's non-determinism in code generation, finding substantial semantic and structural divergence across repeated requests for the same coding problem~\cite{ouyang2025nondeterminism}. This work quantifies the technical phenomenon at the level of a single model and benchmark, but does not address its consequences for collaboration between developers who do not control model version or decoding configuration.

Other existing works treat prompts and instructions as first-class software engineering artifacts. Liang et al.\ interviewed developers building software containing embedded \gls{llm} prompts and argue that prompt development constitutes a distinct form of programming~\cite{10.1145/3729342}. Sclar et al.\ show that \gls{llm} output is highly sensitive to insignificant prompt formatting choices, which is directly relevant to what can be lost when an instruction is rewritten or paraphrased during hand-off~\cite{sclar2024quantifyinglanguagemodelssensitivity}. Villamizar et al.\ propose a research agenda studying prompts as artifacts and report an exploratory survey of 74 practitioners on current prompt management practices~\cite{10.1007/978-3-032-12089-2_32}. Their agenda centers on how prompts are authored, documented, and reused as general artifact-management practice; ours is narrower and more specific, targeting the measurable divergence between executions of the same instruction by different actors ($\Delta$, Sec.~\ref{sec:problem}), and extends explicitly to autonomous, agentic pipelines rather than human-authored prompts alone. 

In the light of the aforementioned non-deterministic nature of \gls{llm}-assisted development, Baltes et al.\ propose community guidelines for reporting model versions, configurations, and prompts to support reproducibility of empirical studies~\cite{baltes2025guidelines}, and a recent systematic review of \gls{llm}-assisted empirical software engineering identifies prompt sensitivity and inconsistency as recurring, under-reported limitations across primary studies~\cite{gomes2026llmassisted}.

Taken together, this literature establishes that (a) \gls{llm}-assisted coding tools are already widely used and studied at the individual level, and (b) \gls{llm} output is measurably non-deterministic and this threatens the validity of research that relies on it.

\section{Research Agenda}
\label{sec:agenda}

We propose to investigate transferability problem through four separate research questions.

\textbf{RQ1:} What forms does instruction non-transfer take in professional, multi-developer and agentic-pipeline environments, and which sources do practitioners already recognize and work around?

\textbf{RQ2:} What is the magnitude of the transferability gap $\Delta = V_{\text{inter}} - V_{\text{intra}}$ for representative instructions, tasks and actor pairings, including a human-to-human natural-language specification baseline?

\textbf{RQ3: } Which factors, including instruction/skill structure, model configuration, and contextual dependencies, govern transferability, and how can their relative influence be modeled?

\textbf{RQ4: } What prompt engineering practices and guidelines support reliable, reproducible collaboration in \gls{llm}-assisted development workflows?

The first two research objectives are focused on the effects that are observed in professional software development environments. The preliminary observation demonstrate that different organizations experience different aspects of the problem and the goal of these RQs is to look deeper at what organizational practices contribute to different outcomes.

The RQ3 and RQ4 are aimed at finding solutions and frameworks to mitigate the prompt transferability problem, both from the technical and organizational perspecives.

\section{Preliminary Results}

To obtain an initial industrial perspective on the problem, we held an exploratory discussion with practitioners from a software organization that focuses on real-time safety-critical software. The organization develops industrial software in C++ and has traditionally emphasized clean code and established software architectures. GitHub Copilot is already used through an enterprise agreement, while current discussions are increasingly focused on agentic development pipelines.

\begin{figure*}[!t]
\centering
\begin{tikzpicture}[
  font=\scriptsize,
  panel/.style={draw=#1, line width=0.6pt, rounded corners=3pt},
  head/.style={anchor=north west, inner sep=0pt, font=\footnotesize,
               align=left},
  box/.style={draw=#1, line width=0.45pt, fill=white, rounded corners=2pt,
              anchor=north west, inner sep=2pt, align=center},
  tag/.style 2 args={draw=#2, fill=#1, line width=0.45pt,
              rounded corners=2pt, anchor=north west, inner sep=2pt,
              align=left, minimum height=1.02cm},
  arr/.style={-{Stealth[length=3.2pt,width=3pt]}, line width=0.6pt, grey},
]

\filldraw[fill=blueF, panel=blueB] (0,0) rectangle (6.3,-2.6);
\node[head, text width=6.0cm] at (0.15,-0.1)
  {\textbf{Use-case scenario I: Sharing LLM specifications between
  developers} \emph{(research setting identified)}};

\node[box=blueB, minimum height=0.42cm, inner xsep=4pt]
  (devA) at (0.15,-0.85) {\textbf{Developer A}};
\node[box=blueB, minimum height=0.42cm, inner xsep=4pt, anchor=west]
  (spec) at ([xshift=0.3cm]devA.east) {\textbf{LLM specification}};
\node[box=blueB, minimum height=0.42cm, inner xsep=4pt, anchor=west]
  (devB) at ([xshift=0.3cm]spec.east) {\textbf{Developer B}};
\draw[arr] (devA.east) -- (spec.west);
\draw[arr] (spec.east) -- (devB.west);

\node[anchor=north west, inner sep=0pt, text width=6.0cm, align=left]
  at (0.15,-1.39)
  {Developer A creates an LLM specification (e.g., prompt, instructions)
  that Developer B uses in the same project. \textbf{Focus:} transfer
  between developers on a common project (RQ2); no industrial results
  reported for this scenario yet.};

\filldraw[fill=greenF, panel=greenB] (6.45,0) rectangle (18,-2.6);
\node[head, text width=11.25cm] at (6.6,-0.1)
  {\textbf{Use-case scenario II: Replicability and verification of an
  agentic pipeline}\\\emph{(preliminary industrial observations)}};

\foreach \x/\w/\t/\d [count=\n] in {%
  6.600/1.66/{Development ticket}/{Task and requirements (e.g., in Jira)},
  8.478/1.66/{Agent / skill selection}/{Assign agent, retrieve relevant
     skills},
  10.356/1.66/{Context retrieval}/{Code context, skills, online resources},
  12.234/1.66/{Agent execution}/{Generate and modify code using tools},
  14.112/1.72/{Code change}/{Implementation},
  16.050/1.80/{Pull request / agent review}/{Create PR; possible agent
     review/\allowbreak approval}}
  \node[box=greenB, text width=\w cm-4pt, minimum height=1.6cm]
    (S\n) at (\x,-0.85) {\textbf{\t}\\[1pt]\d};
\foreach \a/\b in {1/2,2/3,3/4,4/5,5/6}
  \draw[arr] (S\a.east) -- (S\b.west);

\draw[panel=grey, dashed, line width=0.5pt] (0,-2.72) rectangle (18,-4.34);
\node[head] at (0.15,-2.82)
  {\textbf{Factors discussed as potentially influencing reproducibility
  and transferability in the agentic pipeline}};

\foreach \i/\f/\b/\t/\d in {%
  0/fRed/fRedB/{Model settings}/{Parameters, e.g., temperature},
  1/fYel/fYelB/{Retrieved skills}/{Agent skills},
  2/fOra/fOraB/{Online resources}/{Access to external information},
  3/fGrn/fGrnB/{Code context}/{Graph-based code representation},
  4/fPur/fPurB/{LLM caching}/{Caching of model responses},
  5/fPnk/fPnkB/{Network access}/{External access during execution}}
{
  \pgfmathsetmacro{\xx}{0.15+\i*2.35}
  \node[tag={\f}{\b}, text width=2.25cm-4pt] at (\xx,-3.22)
    {\textbf{\t}\\[1pt]\d};
}
\node[tag={fSand}{fSandB}, text width=3.6cm-4pt] at (14.25,-3.22)
  {\textbf{Execution environment}\\[1pt]Docker-based sandboxes,
  Git worktrees, isolated executions};

\filldraw[fill=redF, panel=redB] (0,-4.46) rectangle (6.3,-6.38);
\node[head, text width=6.0cm] at (0.15,-4.56)
  {\textbf{Key preliminary observation} (agentic pipeline)};

\foreach \x/\lab in {0.15/{Execution 1}, 1.75/{Execution 2}}{
  \draw[grey, fill=white, line width=0.5pt, rounded corners=1pt]
    (\x,-4.98) rectangle ++(1.25,-1.3);
  \fill[grey!25] (\x+0.02,-5.0) rectangle ++(1.21,-0.16);
  \foreach \k in {0,1,2} \fill[grey] (\x+0.09+\k*0.085,-5.08) circle (0.022);
  \node[font=\footnotesize\bfseries, text=grey] at (\x+0.625,-5.52)
    {\texttt{</>}};
  \node at (\x+0.625,-5.98) {\lab};
}
\node[font=\small] at (1.575,-5.63) {$\neq$};

\node[draw=redB, fill=white, line width=0.6pt, rounded corners=2pt,
      anchor=north west, text width=3.0cm-4pt, inner sep=2pt,
      minimum height=1.3cm, align=center, font=\scriptsize\bfseries,
      text=redB!75!black] at (3.15,-4.98)
  {Same task + same nominal agent $\rightarrow$ potentially different
  solutions};

\filldraw[fill=blueF, panel=blueB] (6.45,-4.46) rectangle (18,-6.38);
\node[head] at (6.6,-4.56)
  {\textbf{Additional theme: legacy-system evolution}};

\node[box=blueB, text width=2.5cm-4pt, minimum height=1.3cm] (L1)
  at (6.6,-4.98)
  {\textbf{Existing implementation}\\e.g., legacy C++ code from around 2000};
\node[box=blueB, text width=2.7cm-4pt, minimum height=1.3cm] (L2)
  at (9.42,-4.98)
  {\textbf{Extracted requirements or business logic}\\e.g., from a
  finite-state machine};
\node[box=blueB, text width=1.9cm-4pt, minimum height=1.3cm] (L3)
  at (12.44,-4.98)
  {\textbf{Requirements in natural language}};
\node[box=blueB, text width=3.2cm-4pt, minimum height=1.3cm] (L4)
  at (14.66,-4.98)
  {\textbf{Re-implementation in a different environment}\\refactoring
  without changing the existing architecture};
\draw[arr] (L1.east) -- (L2.west);
\draw[arr] (L2.east) -- (L3.west);
\draw[arr] (L3.east) -- (L4.west);

\end{tikzpicture}
    \caption{Preliminary industrial observations of prompt and instruction transferability. The figure distinguishes developer-to-developer sharing of \gls{llm} specifications from the reproducibility of agentic development pipelines, and summarizes the factors discussed in the industrial setting.}
    \label{fig:preliminary-results}
\end{figure*}
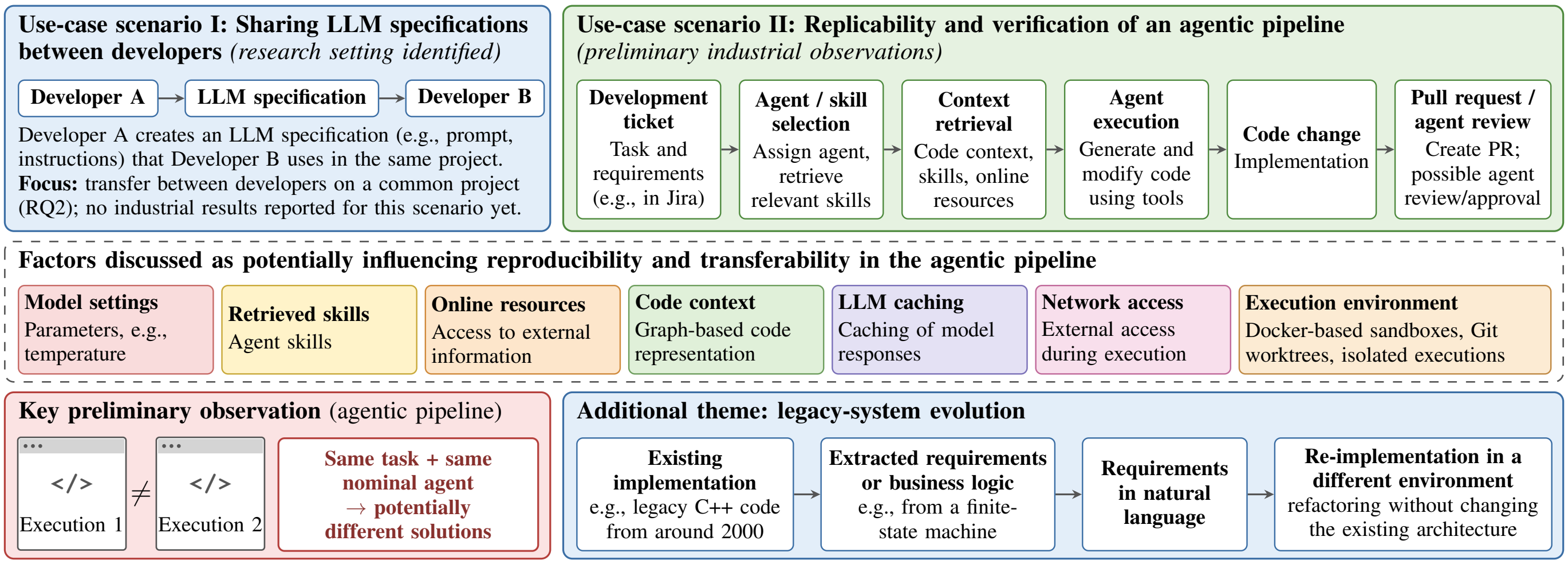

The discussion highlighted two settings in which prompt and instruction transferability becomes relevant. The first concerns the sharing of \gls{llm} specifications between developers working on a common software project. The second concerns the replicability and verification of agentic development pipelines. While both settings motivate our research agenda, the industrial discussion provided substantially richer preliminary observations regarding the second scenario (see Fig.~\ref{fig:preliminary-results} for an overview).

\subsubsection{Use-case scenario I: Sharing \gls{llm} specifications between different developers}

The first scenario concerns a group of developers working on a common software project, where an \gls{llm} specification created by one developer may later be shared and reused by another developer. Such specification may include a prompt, instruction, or other textual description intended to guide an \gls{llm}-assisted development task.

This scenario represents the developer-to-developer transfer problem underlying our research agenda. It provides a setting for investigating how non-transferability manifests in collaborative software engineering environments, as addressed by RQ1, and to what extent prompts transfer reproducibly between engineers and under which conditions they fail, as addressed by RQ2. At this stage, however, our industrial discussion did not provide sufficient evidence to characterize when such developer-to-developer transfers succeed or fail. We treat this scenario as a target for the planned empirical investigation rather than as a preliminary empirical finding.

\subsubsection{Use-case scenario II: Replicability and verification of an agentic pipeline}

The second scenario concerns agentic development pipelines and was discussed in substantially more detail with the industrial practitioners. One workflow considered by the organization begins with a development ticket that is assigned to an agent. The agent may retrieve relevant skills and contextual information, produce an implementation and a pull request, and another agent may subsequently review or approve the result.

A central concern raised during the discussion was determinism. Developers note that executing the same task more than once with the same agent can lead to different solutions. The practical question is therefore not only whether an agent can generate a useful implementation, but also why repeated executions diverge and how this variation can be constrained. This observation provides initial grounding for RQ1 and RQ2 by illustrating how non-transferability may manifest in professional software engineering practice and why reproducibility across executions needs to be studied systematically.

Several factors that may contribute to this variation, including model settings such as temperature, retrieved skills, online resources, graph-based representations of the code used as contextual information, \gls{llm} caching, network access, and the execution environment. These observations provide an initial basis for RQ3, which investigates the factors that govern transferability and how their relative influence can be understood.

The discussion also pointed to emerging practices, in particular, execution isolation through Docker-based sandboxes and Git worktrees, together with the use of graph-based code context. At this stage, we do not claim that these practices improve transferability. Rather, they represent developer-driven attempts to control variation and therefore provide an initial connection to RQ4, which concerns prompt engineering practices and guidelines that may support more reliable and reproducible collaboration in \gls{llm}-assisted development.

An additional challenge is that divergence between agent executions may be difficult to identify and explain at the artifact level. Unlike a failed compilation or a failing test on conventional source code, there may be no single artifact-level mechanism that detects, localizes, or explains why two executions produced different outcomes. The prompt or agent instruction alone may therefore be insufficient to account for the behavior of the complete execution. This concern is consistent with documented non-determinism in \gls{llm}-based code generation and with reproducibility threats increasingly recognized in \gls{llm}-involving empirical software engineering.

These observations are preliminary and stem from a single industrial discussion; they therefore do not establish prevalence or causal relationships. Their role is instead to provide initial industrial grounding for the research agenda. Use-case scenario I motivates the investigation of developer-to-developer transfer under RQ1 and RQ2. Use-case scenario II provides preliminary observations of divergence across repeated agent executions, relevant to RQ1 and RQ2; identifies candidate factors that may influence such divergence, relevant to RQ3; and highlights emerging practitioner attempts to constrain variation through contextualization and execution isolation, relevant to RQ4.

\section{Future Works}

The natural first step towards addressing the research questions outlined above is to conduct a rigorous data collection, spanning different industries, application domains, and organizational formats. Our preliminary observations confirm that there are multiple scenarios on how transferability may affect the development practices and what measures organization take to mitigate it. Therefore, the initial data collection stems from the hypothesis that the transferability problem does indeed postulate itself in the produces artifacts and the ways how organizations shape their work, thus including quantitative and qualitative measurements. This step contributes to the systematic characterization of prompt transferability.

The data collection step is then expected to inform the experimentation phase, involving exploratory studies on the established team practices in organizations and confirmatory experiments designed to establish empirically grounded model of the factors that govern transferability. Those findings in tern are expected to contribute to the development of technical and organizational practitioner-facing guidelines that make \gls{llm}-assisted collaboration more predictable and auditable.

\section{Conclusion}

As \gls{llm}-assisted development moves from individual prototyping into production-grade, collaborative engineering, the field needs to confront a problem that source code never posed: the artifact developers spend the most effort producing does not reliably survive being handed to someone else. We have named this the prompt transferability problem, distinguished it from single-session model non-determinism, and proposed a research agenda to characterize, explain, and mitigate it in real, multi-developer industrial settings.

\atColsEnd{\vfil}

\bibliographystyle{IEEEtran}
\bibliography{references}

\end{document}